\documentclass[conference]{IEEEtran}
\IEEEoverridecommandlockouts

\usepackage{sty/style}
\usepackage{sty/tikzdrawings}
\usepackage{standalone}

\def\BibTeX{{\rm B\kern-.05em{\sc i\kern-.025em b}\kern-.08em
    T\kern-.1667em\lower.7ex\hbox{E}\kern-.125emX}}
\begin{document}

\title{On Physically Consistent Design\\of Large Pixel Antennas\\
\thanks{This work was funded in part by armasuisse and by the Swiss State Secretariat for Education, Research, and Innovation (SERI) under the SwissChips initiative. Moreover, the authors would like to thank Dr.~Raphael Rolny for discussions and suggestions concerning this paper.}
\thanks{The authors used Anthropic Claude Opus 5.5 during preparation of this manuscript for language and grammar editing, and as an auxiliary tool for coding. Claude was not used to generate scientific results or conclusions. All AI-assisted suggestions and outputs were independently evaluated and, where applicable, verified by the authors, who take full responsibility for the content of the manuscript.}
}
\author{\IEEEauthorblockN{Georg Schwan, Jaden Holborn, Alexander Stutz-Tirri, and Christoph Studer
\\[0.3cm]
\em ETH Zurich, Switzerland; email: gschwan@ethz.ch, jholborn@ethz.ch, alstutz@ethz.ch, and studer@ethz.ch
}
}

\maketitle
 

\begin{abstract}

Antenna design relies heavily on technical expertise and on time-consuming full-wave electromagnetic (EM) simulations.
Computer-assisted, model-based antenna design is a step towards automating and accelerating the design process.
One antenna type that is particularly well suited for this paradigm is the pixel antenna, which consists of metallic pixels linked by potential connections that can be either realized or left open.
Circuit-theory-based models are a promising way to describe such antennas.
However, it is unclear whether these models remain accurate for large pixel antennas with hundreds of potential connections.
Using full-wave EM simulations and real-world measurements, we show that the accuracy of circuit-theory-based models scales favorably with the number of potential connections.
Consequently, circuit-theory-based modeling is suitable for the computer-assisted design of large pixel antennas. 
\end{abstract}

\section{Introduction}\label{sec:introduction}

Antenna design still relies heavily on the technical expertise of a designer and on a large number of time-consuming full-wave electromagnetic (EM) simulations~\cite{koziel_ogurtsov_antenna_design_by_simulation_driven_optimization}.
A step towards automating and accelerating this process is computer-assisted and model-based antenna design. 
Central to such a design approach is the availability of an antenna model that is both \emph{efficient} and \emph{physically consistent}. 
Here, we use \emph{efficient} to indicate that the model is computationally lightweight enough to predict the behavior of a large number of candidate antennas in reasonable time.
Moreover, we use \emph{physically consistent} to indicate that the model's predictions satisfy Maxwell's equations. 

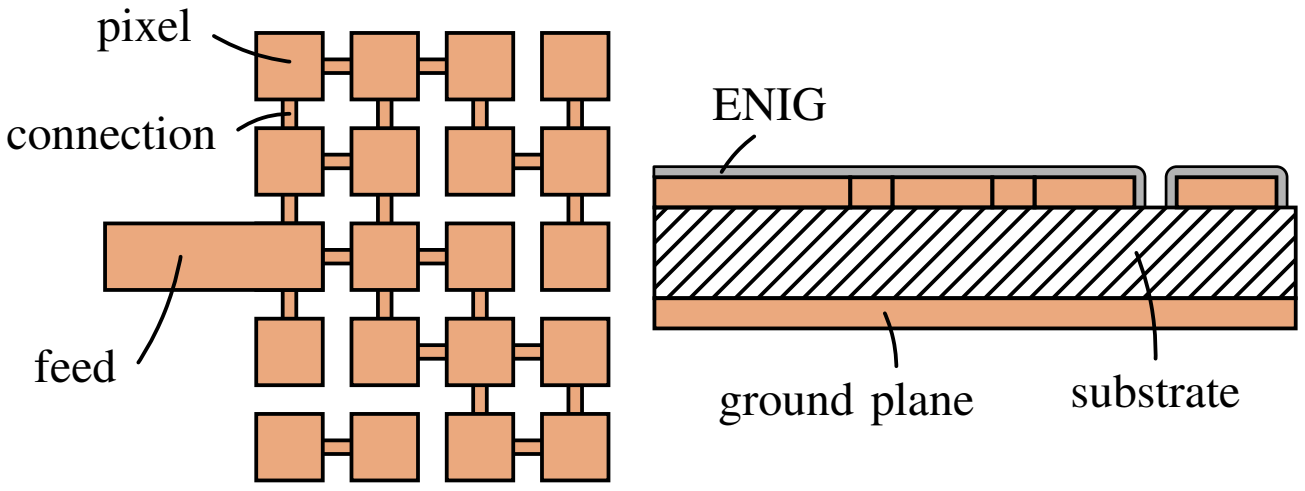
\begin{figure}
    \centering
    \subfloat[top view]{\begin{tikzpicture}


\def\pxS{4.4}       
\def\pxG{1.9}       
\def\pxW{0.9}       
\def\pxL{10}        
\pgfmathsetmacro{\pxP}{\pxS+\pxG}  


\def\pxOpenH{1/0, 0/1, 2/2, 1/3, 2/4}
\def\pxOpenV{0/0, 1/0, 3/1, 2/2}

\definecolor{pxcopper}{HTML}{E07B39}


\tikzset{myfig/.pic={
  \begin{scope}[x=1mm, y=1mm, font=\small]

    \foreach \i in {0,...,2} {
        \foreach \j in {0,...,4} {
            \filldraw[td/narrow, fill=pxcopper!65]
                ({\i*\pxP+\pxS-0.5}, {\j*\pxP+(\pxS-\pxW)/2})
                rectangle ++({\pxG+1}, {\pxW});
        }
    }
    \foreach \i in {0,...,3} {
        \foreach \j in {0,...,3} {
            \filldraw[td/narrow, fill=pxcopper!65]
                ({\i*\pxP+(\pxS-\pxW)/2}, {\j*\pxP+\pxS-0.5})
                rectangle ++({\pxW}, {\pxG+1});
        }
    }

    \foreach \i/\j in \pxOpenH {
        \fill[white] ({\i*\pxP+\pxS}, {\j*\pxP}) rectangle ++(\pxG, \pxS);
    }
    \foreach \i/\j in \pxOpenV {
        \fill[white] ({\i*\pxP}, {\j*\pxP+\pxS}) rectangle ++(\pxS, \pxG);
    }

    \foreach \i in {0,...,3} {
        \foreach \j in {0,...,4} {
            \filldraw[td/narrow, fill=pxcopper!65]
                ({\i*\pxP}, {\j*\pxP}) rectangle ++(\pxS, \pxS);
        }
    }

    \filldraw[td/narrow, fill=pxcopper!65]
        ({-\pxL}, {2*\pxP}) rectangle (\pxS, {2*\pxP+\pxS});


    \node[anchor=east] at (-3, {4*\pxP+\pxS+0.2}) {pixel};
    \tdLabelLine{({\pxS/2}, {4*\pxP+\pxS/2+0.3})}
                {(-2.8, {4*\pxP+\pxS-0.2})}{0.1}

    \node[anchor=east] at (-1.4, {3*\pxP+\pxS-0.3}) {connection};
    \tdLabelLine{({\pxS/2}, {3*\pxP+\pxS+\pxG/2})}
                {(-1.2, {3*\pxP+\pxS-0.1})}{-0.15}

    \node[anchor=east] at ({-\pxL/2-3}, {2*\pxP-5}) {feed};
    \tdLabelLine{({-\pxL/2}, {2*\pxP+\pxS/2})}
                {({-\pxL/2-2.8}, {2*\pxP-4.8})}{0.1}
  \end{scope}
}}


\tdPrintFig[padding=0.5mm, width=0.5\columnwidth]{myfig}

\end{tikzpicture}}
    \hfill
    \subfloat[cross-sectional view]{\begin{tikzpicture}


\def\pxS{5.2}       
\def\pxG{2.2}       
\def\pxL{5}         
\def\pxConn{0, 1}   
\def\pxTM{2}        
\def\pxTS{6}        
\def\pxTG{2}        
\def\pxTE{0.7}      
\def\pxXS{1.27}     
\pgfmathsetmacro{\pxP}{\pxS+\pxG}          
\pgfmathsetmacro{\pxR}{3*\pxP+\pxS+1}      

\definecolor{pxcopper}{HTML}{E07B39}  
\def\pxCopper#1{%
    \path[#1] ({-\pxL}, \yG) rectangle (\pxR, \yS);          
    \path[#1] ({-\pxL}, \yM) rectangle (\pxS, 0);            
    \foreach \i in {1,...,3} {                               
        \path[#1] ({\i*\pxP}, \yM) rectangle ({\i*\pxP+\pxS}, 0);
    }
    \foreach \i in \pxConn {                                 
        \path[#1] ({\i*\pxP+\pxS}, \yM) rectangle ({(\i+1)*\pxP}, 0);
    }
}


\tikzset{myfig/.pic={
  \begin{scope}[x=\pxXS mm, y=1mm, font=\small]

    \pgfmathsetmacro{\yM}{-\pxTM}          
    \pgfmathsetmacro{\yS}{\yM-\pxTS}       
    \pgfmathsetmacro{\yG}{\yS-\pxTG}       

    \begin{scope}
        \clip ({-\pxL}, \yS) rectangle (\pxR, \yM);
        \foreach \x in {-40,-38.5,...,40} {
            \draw[td/hatch] ({\x/\pxXS}, \yS) -- ++({\pxTS/\pxXS}, \pxTS);
        }
    \end{scope}

    \pxCopper{fill=pxcopper!65}

    \pgfmathsetmacro{\xE}{\pxTE/\pxXS}     
    \filldraw[fill=black!30, draw=black, td/fine, line join=round]
        ([xshift=0.5*\tdvalue{fine width}-0.5*\tdvalue{narrow width}]{-\pxL}, 0)
        -- ([xshift=0.5*\tdvalue{fine width}-0.5*\tdvalue{narrow width}]{-\pxL}, \pxTE)
        [rounded corners=\pxTE mm] -- ({2*\pxP+\pxS+\xE}, \pxTE)
        [sharp corners] -- ({2*\pxP+\pxS+\xE}, \yM)
        -- ({2*\pxP+\pxS}, \yM) -- ({2*\pxP+\pxS}, 0) -- cycle;
    \filldraw[fill=black!30, draw=black, td/fine, line join=round]
        ({3*\pxP}, \yM) -- ({3*\pxP-\xE}, \yM)
        [rounded corners=\pxTE mm] -- ({3*\pxP-\xE}, \pxTE)
        -- ({3*\pxP+\pxS+\xE}, \pxTE)
        [sharp corners] -- ({3*\pxP+\pxS+\xE}, \yM)
        -- ({3*\pxP+\pxS}, \yM) -- ({3*\pxP+\pxS}, 0) -- ({3*\pxP}, 0)
        -- cycle;

    \draw[td/narrow] ({-\pxL}, \yS) rectangle (\pxR, \yM);   
    \pxCopper{td/narrow, draw}


    \pgfmathsetmacro{\xGap}{2*\pxP+\pxS+\pxG/2}   
    \node[anchor=south] at ({\xGap}, -16.5) {substrate};
    \tdLabelLine{(\xGap-1, {(\yM+\yS)/2})}{({\xGap}, -12)}{0.1}

    \node[anchor=south] at (1, 2.5) {ENIG};
    \tdLabelLine{(-1.5, {\pxTE/2})}{(0.2, 2.7)}{0.1}

    \node[anchor=north] at (5, {\yG-2.3}) {ground plane};
    \tdLabelLine{(7, {(\yS+\yG)/2})}{(7.6, {\yG-2.5})}{0.1}
  \end{scope}
}}


\tdPrintFig[padding=3mm, width=0.49\columnwidth]{myfig}

\end{tikzpicture}}
\caption{(a)~Top view and (b)~cross-sectional view through the center of a pixel antenna. The antenna consists of metallic pixels on a substrate above a metallic ground plane and is excited through a feed. Between each pair of neighboring pixels, there is a potential connection that is either open (air) or closed (metal). The metal on the top side is covered by a surface finish (e.g., electroless nickel immersion gold, ENIG).}
\label{fig:pixel_illustration}
\end{figure}

One antenna type that is particularly well suited for computer-assisted and model-based design is the \emph{pixel antenna}~\cite{soltani_design_and_optimization_of_multiport_pixel_antennas}. 
Pixel antennas---as considered in this work---consist of metallic \emph{pixels} that are, depending on their \emph{configuration}, joined by metallic \emph{connections} (see~\fref{fig:pixel_illustration}).
In this work, we consider pixel antennas whose configuration is fixed at design time, i.e., before the antenna is fabricated.\footnote{Reconfigurable pixel antennas, i.e., pixel antennas whose connections can be configured at runtime (e.g., via RF switches), also exist (see, e.g.,~\cite{pringle_a_reconfigurable_aperture_antenna_based_on_switched_links_between_electrically_small_metallic_patches,rodrigo_reconfigurable_pixel_antennas_for_communications}).}
Consequently, the process of designing a pixel antenna is equivalent to choosing the configuration of its connections, i.e., which pixels are connected and which are not.
Existing efficient and physically consistent modeling approaches for pixel antennas are based on circuit theory (see, e.g.,~\cite{soltani_design_and_optimization_of_multiport_pixel_antennas} and~\cite{perruisseau_carrier_contributions_to_the_modeling_and_design_of_reconfigurable_reflecting_cells_embedding_discrete_control_elements}). 
In such circuit-theory-based models, which we call \emph{circuit models} for short, the non-configurable pixels are represented as a circuit-theoretic multiport, and each potential connection corresponds to one circuit-theoretic port of this multiport.  
To predict the behavior of a pixel antenna with such a model, each of these ports is terminated with a low impedance if the corresponding potential connection is closed and with a high impedance if it is open. 
Such circuit models are efficient because the parameters of the multiport that represents the (non-configurable) pixels can be obtained from a single full-wave EM simulation---the behavior of a pixel antenna with any configuration can then be predicted in milliseconds using conventional circuit theory.
Whether circuit models are also physically consistent depends on how well the potential connections can actually be represented by an impedance that is connected to the non-configurable pixels via a circuit-theoretic port. 
Specifically, the current distribution over the cross-section of such a port is typically assumed to be uniform, even though the actual current distributions in metallic connections are, in general, not uniform. 
Hence, replacing the potential connections with impedances that are connected via ports is an approximation, which can cause a prediction error in the circuit model. 
Existing results indicate that this prediction error is small for pixel antennas with tens of potential connections~\cite{shen_wong_murch_antenna_coding_empowered_by_pixel_antennas}, and such models have been used for pixel antennas with up to around 200~potential connections~\cite{chen_cheng_yang_liao_peng_ding_an_efficient_near_field_equivalent_source_based_internal_multiport_method_for_analysis_and_optimization_of_pixel_antennas}.
However, to the best of our knowledge, no study has systematically investigated how the prediction error of circuit models for pixel antennas scales with the number of potential connections. 
It therefore remains an open question whether circuit models stay physically consistent for pixel antennas with several hundred potential connections. 

\subsection{Contributions}

This work makes three contributions.
First, we investigate how the agreement between the predictions of a circuit-theory-based model for pixel antennas and Maxwell's equations (i.e., the physical consistency of the model) scales with the number of potential connections.
Specifically, we compare the predictions of such a model with full-wave EM simulations for pixel antennas with up to almost 1000~potential connections.
Second, using a computer-assisted process, we (i) design, (ii) fabricate, and (iii) measure pixel antennas with various numbers of potential connections.
Third, we explain step by step how to accurately simulate pixel antennas with a full-wave EM simulator, which is rarely discussed in the literature.

\subsection{Notation}
We denote general vectors and matrices using lowercase (e.g.,~$\vect{a}$) and uppercase (e.g.,~$\mat{A}$) boldface, respectively.
For phasors (cf.~\cite[Def.~1]{stutz_schwan_studer_efficient_and_physically_consistent_modeling_of_reconfigurable_electromagnetic_structures}) and phasor vectors, we use red sans-serif (e.g.,~$\phs{a}$) and red sans-serif boldface (e.g.,~$\phv{a}$).
We indicate the transpose and conjugate transpose by the superscripts~$^\T$ and~$^\He$, respectively.
We use $\diag(\vect{a})$ for the diagonal matrix with the elements of the vector~$\vect{a}$ on the main diagonal, $\|\cdot\|_2$ for the Euclidean norm, $|\cdot|$ for the absolute value, and blackboard bold font for operators (e.g.,~$\mathbb{S}$).
We define the imaginary unit by $j^2=-1$.
For a complex number $z\in\mathbb{C}$, the real and imaginary parts are $\Re\{z\}$ and~$\Im\{z\}$, respectively. 
At frequency~$f$, we define the free-space wavenumber as \mbox{$k\triangleq 2\pi f\sqrt{\mu_\up{0}\varepsilon_\up{0}}$}, free-space impedance as $Z_\up{0}\triangleq\sqrt{\mu_\up{0}/\varepsilon_\up{0}}$, and free-space wavelength as $\lambda\triangleq (\sqrt{\varepsilon_\up{0} \mu_\up{0}}f)^{-1}$, using the permeability $\mu_\up{0}$ and permittivity~$\varepsilon_\up{0}$ of free space.
We adopt the physicist's spherical coordinates~\cite{ISO_quantities_and_units_2_mathematics}~$(r,\,\theta,\,\varphi)$ representing radial distance, polar angle, and azimuthal angle, with corresponding local unit vectors~$\hat{\vect{r}}$,~$\hat{\vect{\theta}}$, and~$\hat{\vect{\varphi}}$.
We denote the set of all angles by $\Omega\triangleq[0,\pi]\times[0,2\pi)$. 

\section{Framework}\label{sec:framework}
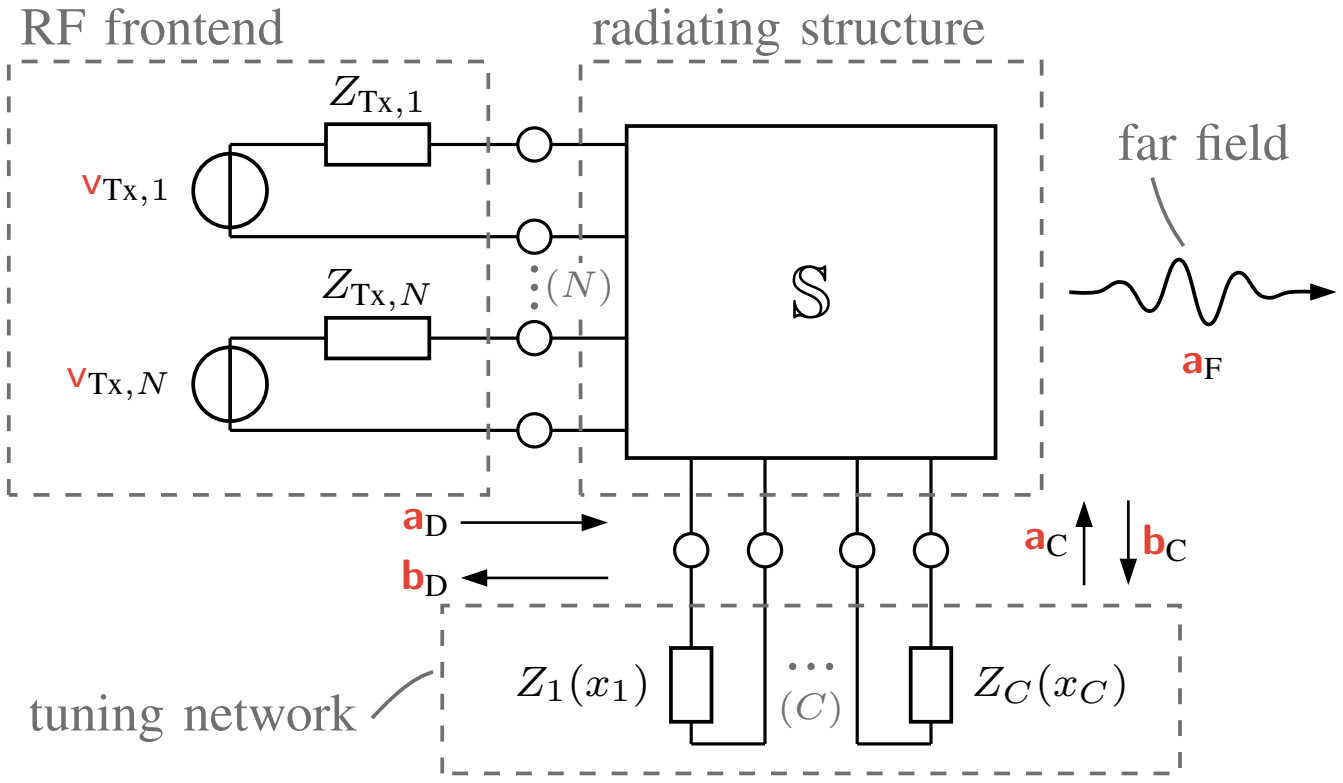
\begin{figure}[t]
    \centering
    {
\small
\begin{tikzpicture}[scale=1.22]


\def\cmH{.25}            
\def\cmV{.2}            
\def\cmTop{4.2}          
\def\cmBot{.34}        
\def\cmLeft{-.45}       
\def\cmXsrc{.75}        
\def\cmXzt{1.55}        
\def\cmXa{2.4}          
\def\cmXc{5.15}          
\def\cmFFgap{.15}        
\def\cmYsep{1.55}        
\def\cmSRl{2.9}         
\def\cmSRr{4.9}
\def\cmSRb{2.05}
\def\cmSRt{3.85}
\def\cmYfeedA{3.5}      
\def\cmYfeedN{2.45}      
\def\cmXconA{3.45}       
\def\cmXconC{4.35}       
\def\cmYload{.82}        
\def\cmYend{.5}        
\def\cmXwave{5.5}
\def\cmTNl{1.9}         
\def\cmTNr{5.9}        
\pgfmathsetmacro{\cmYsr}{(\cmSRb+\cmSRt)/2}

\def\cmBorder#1{
    \draw[line width=.7pt, color=grey, dashed] #1;
}

\tikzset{cmArrow/.style={line width=.5pt, arrows={-Stealth[inset=0, length=5pt, angle'=35]}}}


\foreach \y/\n in {\cmYfeedA/1, \cmYfeedN/N}{
    \draw[line width=.6pt] (\cmXsrc,\y+\cmH) -- (\cmSRl,\y+\cmH);
    \draw[line width=.6pt] (\cmXsrc,\y-\cmH) -- (\cmSRl,\y-\cmH);
    \draw[line width=.6pt] (\cmXsrc,\y-\cmH) -- (\cmXsrc,\y+\cmH);

    \draw[line width=.7pt, fill=white] (\cmXsrc,\y) circle (.2);
    \draw[line width=.7pt] (\cmXsrc,\y-.2) -- (\cmXsrc,\y+.2);
    \node[anchor=east] at (\cmXsrc-.22,\y) {\footnotesize $\phs{v}_{\up{Tx},\n}$};

    \draw[line width=.7pt, fill=white] (\cmXzt-.28,\y+\cmH-.11) rectangle (\cmXzt+.28,\y+\cmH+.11);
    \node[anchor=south, inner sep=1pt] at (\cmXzt,\y+\cmH+.11) {\footnotesize $Z_{\up{Tx},\n}$};
}

\foreach \x/\c/\sd/\anc in {\cmXconA/1/-1/east, \cmXconC/C/1/west}{
    \draw[line width=.6pt] (\x-\cmV,\cmSRb) -- (\x-\cmV,\cmYend);
    \draw[line width=.6pt] (\x+\cmV,\cmSRb) -- (\x+\cmV,\cmYend);
    \draw[line width=.6pt] (\x-\cmV,\cmYend) -- (\x+\cmV,\cmYend);

    \draw[line width=.7pt, fill=white] (\x+\sd*\cmV-.11,\cmYload-.2) rectangle (\x+\sd*\cmV+.11,\cmYload+.2);
    \node[anchor=\anc] at (\x+\sd*\cmV+\sd*.13,\cmYload) {\footnotesize $Z_{\c}(x_{\c})$};
}


\def\cmGap{.25}         
\def\cmVGap{.3}         
\cmBorder{(\cmLeft,\cmYsep+\cmVGap) rectangle (\cmXa-\cmGap,\cmTop)}
\cmBorder{(\cmXa+\cmGap,\cmYsep+\cmVGap) rectangle (\cmXc,\cmTop)}
\cmBorder{(\cmTNl,\cmBot) rectangle (\cmTNr,\cmYsep-\cmVGap)}

\node[anchor=south west, color=grey, inner sep=2pt, text depth=.25ex] at (\cmLeft,\cmTop) {\normalsize RF frontend};
\node[anchor=south west, color=grey, inner sep=2pt, text depth=.25ex] (cmRStitle) at (\cmXa+\cmGap,\cmTop) {\normalsize radiating structure};
\node[anchor=east, color=grey, inner sep=2pt] at (\cmTNl-.4,\cmBot+.3) {\normalsize tuning network};
\draw[line width=.7pt, color=grey] plot[smooth, tension=1] coordinates {(\cmTNl-.38,\cmBot+.3) (\cmTNl-.2,\cmBot+.47) (\cmTNl-0.05,\cmBot+.55)};
\node[anchor=south west, color=grey, inner sep=2pt] (cmFFtitle) at (\cmXc+\cmFFgap+.2,\cmYsr+.65) {\normalsize far field};
\draw[line width=.7pt, color=grey] plot[smooth, tension=1] coordinates {(\cmXc+\cmFFgap+.45,\cmYsr+.62) (\cmXc+\cmFFgap+.52,\cmYsr+.42) (\cmXc+\cmFFgap+.62,\cmYsr+.25)};

\draw[line width=.7pt, fill=white] (\cmSRl,\cmSRb) rectangle (\cmSRr,\cmSRt);
\node at (\cmSRl/2+\cmSRr/2,\cmYsr) {\Large $\oper{S}$};

\foreach \y in {\cmYfeedA, \cmYfeedN}{
    \draw[line width=.6pt, fill=white] (\cmXa,\y+\cmH) circle (.09);
    \draw[line width=.6pt, fill=white] (\cmXa,\y-\cmH) circle (.09);
}
\foreach \x in {\cmXconA, \cmXconC}{
    \draw[line width=.6pt, fill=white] (\x-\cmV,\cmYsep) circle (.09);
    \draw[line width=.6pt, fill=white] (\x+\cmV,\cmYsep) circle (.09);
}

\def\cmDotSep{.1}
\foreach \d in {-\cmDotSep,0,\cmDotSep}{
    \fill[color=grey] (\cmXa,\cmYfeedA/2+\cmYfeedN/2+\d) circle (.02);
    \fill[color=grey] (\cmXconA/2+\cmXconC/2+\d,\cmYload+.1) circle (.02);
}
\node[anchor=west, color=grey, fill=white, inner xsep=.5pt, inner ysep=1pt] at (\cmXa+.03,\cmYfeedA/2+\cmYfeedN/2) {\scriptsize $(N)$};
\node[anchor=north, color=grey, inner sep=1pt] at (\cmXconA/2+\cmXconC/2,\cmYload) {\scriptsize $(C)$};


\draw[shift={(\cmXc+\cmFFgap,\cmYsr)}, line width=.7pt] plot[smooth, tension=.8] coordinates {(0,0) (.15,0) (.3,.05) (.45,-.1) (.6,.175) (.75,-.175) (.9,.1) (1.05,-.025) (1.2,0) (1.35,0)};
\draw[shift={(\cmXc+\cmFFgap,\cmYsr)}, arrows={-Stealth[inset=0, length=5pt, angle'=35]}] (1.35,0) -- (1.45,0);


\def\cmYwave{\cmYsep}
\draw[cmArrow] (\cmXa-.4,\cmYwave+.15) -- (\cmXa+.4,\cmYwave+.15);
\node[anchor=east, inner sep=1pt] at (\cmXa-.42,\cmYwave+.15) {\footnotesize $\phv{a}_\up{D}$};
\draw[cmArrow] (\cmXa+.4,\cmYwave-.15) -- (\cmXa-.4,\cmYwave-.15);
\node[anchor=east, inner sep=1pt] at (\cmXa-.42,\cmYwave-.15) {\footnotesize $\phv{b}_\up{D}$};

\draw[cmArrow] (\cmXwave-.12,\cmYsep-.19) -- (\cmXwave-.12,\cmYsep+.27);
\node[anchor=east, inner sep=1pt] at (\cmXwave-.16,\cmYsep+.04) {\footnotesize $\phv{a}_\up{C}$};
\draw[cmArrow] (\cmXwave+.12,\cmYsep+.27) -- (\cmXwave+.12,\cmYsep-.19);
\node[anchor=west, inner sep=1pt] at (\cmXwave+.16,\cmYsep+.04) {\footnotesize $\phv{b}_\up{C}$};

\node[anchor=north] at (\cmXc+\cmFFgap+.725,\cmYsr-.24) {\footnotesize $\phv{a}_\up{F}$};

\end{tikzpicture}
}
\caption{Circuit-theory-based pixel antenna model. In the center, the \emph{radiating structure} represents the non-configurable components, such as the pixels and the ground plane. 
The \emph{tuning network} represents the configurable potential connections with a low impedance if a potential connection is closed and with a high impedance if it is open. 
The \emph{RF frontend} represents the power amplifiers ($N\geq1$) that drive the feed ports of the \emph{radiating structure}. 
For given power amplifier excitation voltages~$\phv{v}_\up{Tx}$ and a given configuration~$(Z_1(x_1),\ldots,Z_C(x_C))$, the circuit model predicts the resulting outgoing far-field power-wave pattern~$\phv{a}_\up{F}$.}
\label{fig:circuit_model}
\end{figure}

The circuit-theory-based model used throughout this work is based on~\cite[Sec.~II]{stutz_schwan_studer_efficient_and_physically_consistent_modeling_of_reconfigurable_electromagnetic_structures}. 
The structure of this circuit model is depicted in~\fref{fig:circuit_model}. 

\subsection{Circuit-Theory-Based Pixel Antenna Model}\label{sec:circuit_model}

We first consider the EM waves that an antenna radiates into its far-field region.
To this end, let $\phv{E}(r,\theta,\varphi)\in\mathbb{C}^3$ denote the phasor vector of the electric field at the coordinates~$(r,\theta,\varphi)$.
Far away from a transmitting antenna, the electric field can be approximated using~\cite[Eq.~5.12]{nieto_vesperinas_scattering_and_diffraction_in_physical_optics}
\begin{align}
    \lim_{r\rightarrow\infty}
    r\,\phv{E}(r,\theta,\varphi)
    =
    \phv{E}^\nearrow(\theta,\varphi)e^{-jkr},
    \label{eq:far_field_limit}
\end{align}
where $\phv{E}^\nearrow(\theta,\varphi)\in\mathbb{C}^3$ is the outgoing far-field pattern of the electric field. 
In the far-field region, this pattern (i) is practically transverse with respect to the radial direction~$\hat{\vect{r}}$ and (ii) also fully determines the magnetic field. 
Consequently, the following outgoing far-field power-wave pattern fully describes the EM waves radiated into the far-field region:
\begin{align}
    \phv{a}_\up{F}:\Omega\rightarrow\mathbb{C}^2,
    \,
    (\theta,\varphi)\mapsto
    \frac{1}{\sqrt{Z_\up{0}}}
    \begin{bmatrix}
        \hat{\vect{\theta}}^\T\phv{E}^\nearrow(\theta,\varphi)
        \\
        \hat{\vect{\varphi}}^\T\phv{E}^\nearrow(\theta,\varphi)
    \end{bmatrix}\!.
    \label{eq:far_field_power_wave}
\end{align}

In order to describe the internal behavior of the antenna, we rely on scattering parameters and circuit-theoretic power waves (cf.~\cite[Eq.~1]{kurokawa_power_waves_and_scattering}). 
As shown in~\fref{fig:circuit_model}, our circuit model comprises three subsystems: (i) the \emph{radiating structure}, (ii) the \emph{tuning network}, and (iii) the \emph{RF frontend}. 
The radiating structure consists of the non-configurable---and radiating---parts of the antenna, such as the pixels, the feeds, and the ground plane. 
We denote the number of feeds by~$N\in\mathbb{N}$ and the number of potential connections by~$C\in\mathbb{N}$. 
Consequently, the radiating structure's interface to the rest of the pixel antenna consists of a total of~$M\triangleq N+C$ circuit-theoretic ports. 
Let~$\phv{a}_\up{R}\in\mathbb{C}^M$ and~$\phv{b}_\up{R}\in\mathbb{C}^M$ denote the incoming and outgoing circuit-theoretic power waves at these~$M$ ports, respectively. 
We can now describe the input-output behavior of the radiating structure by 
\begin{align}
    \begin{bmatrix} \phv{b}_\up{R} \\ \phv{a}_\up{F} \end{bmatrix}
    =
    \underbrace{
    \begin{bmatrix} \oper{S}_\up{RR} \\ \oper{S}_\up{FR} \end{bmatrix}
    }_{\triangleq\,\oper{S}}
    \phv{a}_\up{R}.
    \label{eq:radiating_structure}
\end{align}
Here, \mbox{$\oper{S}_\up{RR}:\mathbb{C}^M\rightarrow\mathbb{C}^M$} and \mbox{$\oper{S}_\up{FR}:\mathbb{C}^M\rightarrow L^2$} are linear operators.\footnote{We denote by $L^2$ the space of square-integrable functions from~$\Omega$ to~$\mathbb{C}^2$. Moreover, to simplify notation, some of the notation used in this work is not fully consistent with the notation used in~\cite{stutz_schwan_studer_efficient_and_physically_consistent_modeling_of_reconfigurable_electromagnetic_structures}. For example, here we write $\oper{S}_\up{RR}$ instead of $\oper{S}_{\up{R}_\up{RR}}$.}
Both operators can be extracted from a \emph{single} full-wave EM simulation~\cite[Sec.~II-G]{stutz_schwan_studer_efficient_and_physically_consistent_modeling_of_reconfigurable_electromagnetic_structures}.\footnote{Strictly speaking, $\oper{S}_\up{FR}$ can only be extracted for finitely many directions. 
However, as shown in~\cite[Thm.~2]{koelle_stutz_tirri_studer_on_the_complexity_of_electromagnetic_far_field_modeling}, the error that results from extracting $\oper{S}_\up{FR}$ for only finitely many directions decays superexponentially once the number of directions exceeds a certain critical value.} 
The power-wave vectors and the linear operators above can be partitioned according to whether the power waves correspond to the~$N$ feeds or to the~$C$ potential connections as 
\begin{align}
    \phv{a}_\up{R}
    &=
    \begin{bmatrix} \phv{a}_\up{D} \\ \phv{a}_\up{C} \end{bmatrix}\!,&
    \quad
    \phv{b}_\up{R}
    &=
    \begin{bmatrix} \phv{b}_\up{D} \\ \phv{b}_\up{C} \end{bmatrix}\!,
    \label{eq:port_partition}
    \\
    \oper{S}_\up{RR}
    &=
    \begin{bmatrix}
    \oper{S}_\up{DD} & \oper{S}_\up{DC} \\
    \oper{S}_\up{CD} & \oper{S}_\up{CC}
    \end{bmatrix}\!,&
    \quad
    \oper{S}_\up{FR}
    &=
    \begin{bmatrix} \oper{S}_\up{FD} & \oper{S}_\up{FC} \end{bmatrix}\!.
    \label{eq:block_partition}
\end{align}

The tuning network models the $C$ potential connections, which are the only configurable parts of a pixel antenna.
We describe their configuration---i.e., which pixels are connected and which are not---with the configuration vector
\begin{align}
    \vect{x}
    \triangleq
    [x_1\;\cdots\;x_C]^\T\in\{0,1\}^C,
    \label{eq:configuration}
\end{align}
where $x_c=0$ indicates that the $c$th potential connection is open (not connected) and $x_c=1$ that the $c$th potential connection is closed (connected).
In what follows, we denote the high impedance of an open potential connection by~$Z_\up{open}$ and the low impedance of a closed potential connection by~$Z_\up{closed}$, so that the actual impedance of the~$c$th potential connection is given by
\begin{align}
    Z_c(x_c)
    \triangleq
    \begin{cases}
        Z_\up{open} & \text{if } x_c=0,\\
        Z_\up{closed} & \text{if } x_c=1.
    \end{cases}
    \label{eq:connection_impedance}
\end{align}
Moreover, we denote the reflection coefficient of the $c$th potential connection by
\begin{align}
    \Gamma_c(x_c)
    \triangleq
    \frac{Z_c(x_c)-R_\up{0}}{Z_c(x_c)+R_\up{0}},
    \label{eq:connection_reflection}
\end{align}
where $R_\up{0}$ denotes the reference impedance of the scattering parameters.
Consequently, the power waves at the potential connection ports are related by
\begin{align}
    \phv{a}_\up{C}
    =
    \mat{\Gamma}(\vect{x})\,\phv{b}_\up{C},
    \label{eq:tuning_network}
\end{align}
where the reflection matrix~$\mat{\Gamma}(\vect{x})$ is given by 
\begin{align}
    \mat{\Gamma}(\vect{x})
    \triangleq
    \diag\big([\Gamma_1(x_1)\;\cdots\;\Gamma_C(x_C)]\big).
    \label{eq:reflection_matrix}
\end{align}

Finally, the RF frontend consists of $N$ power amplifiers~(PAs), which we model using their Th\'evenin-equivalent circuits. 
In what follows, we denote the respective equivalent voltages and impedances by
\begin{align}
    \phv{v}_\up{Tx}
    &\triangleq
    [\phs{v}_{\up{Tx},1}\;\cdots\;\phs{v}_{\up{Tx},N}]^\T,
    \\
    \mat{Z}_\up{Tx}
    &\triangleq
    \diag\big([Z_{\up{Tx},1}\;\cdots\;Z_{\up{Tx},N}]\big).
\end{align}

\subsection{Input-Output Relationship}\label{sec:input_output}

For the remainder of this work, we consider pixel antennas with a single feed port so that $N=1$.\footnote{The extension to the $N>1$ case is possible but omitted here for simplicity.}
Consequently, for a given pixel antenna configuration, the input of our circuit model is the PA voltage~$\phs{v}_\up{Tx}$ (a scalar, since $N=1$), and its output is the outgoing far-field power-wave pattern~$\phv{a}_\up{F}$.
Combining~\fref{eq:radiating_structure}, \fref{eq:block_partition}, and~\fref{eq:tuning_network} with the Th\'evenin-equivalent circuit of the PA yields the input-output relationship
\begin{align}
    \phv{a}_\up{F}
    &=
    \mathbb{G}(\vect{x})\,\phs{v}_\up{Tx},
    \label{eq:input_output}
\end{align}
where the gain operator~$\oper{G}(\vect{x})$ is given by
\begin{align}
    \mathbb{G}(\vect{x})
    \triangleq
    \frac{K}{1-S_\up{RF}\,\Gamma_\up{in}(\vect{x})}
    \big(
    \oper{S}_\up{FD}
    +
    \oper{S}_\up{FC}\,
    \mat{L}(\vect{x})\,
    \oper{S}_\up{CD}
    \big).
    \label{eq:gain_operator}
\end{align}
Here, we use the following auxiliary quantities:
\begin{align}
    \mat{L}(\vect{x})
    &\triangleq
    \big(\mat{I}_{C}-\mat{\Gamma}(\vect{x})\,\oper{S}_\up{CC}\big)^{-1}
    \mat{\Gamma}(\vect{x}),
    \label{eq:connection_matrix}
    \\
    \Gamma_\up{in}(\vect{x})
    &\triangleq
    \oper{S}_\up{DD}
    +
    \oper{S}_\up{DC}\,
    \mat{L}(\vect{x})\,
    \oper{S}_\up{CD},
    \label{eq:input_reflection}
    \\
    K
    &\triangleq
    \frac{\sqrt{R_\up{0}}}{Z_\up{Tx}+R_\up{0}},
    \\
    S_\up{RF}
    &\triangleq
    \frac{Z_\up{Tx}-R_\up{0}}{Z_\up{Tx}+R_\up{0}}.
\end{align}
Note that $\Gamma_\up{in}(\vect{x})$ is the input reflection coefficient of the pixel antenna, which relates the power waves at the feed port as~\mbox{$\phs{b}_\up{D}=\Gamma_\up{in}(\vect{x})\,\phs{a}_\up{D}$}.

\subsection{Realized Gain}\label{sec:realized_gain}
In this work, we evaluate pixel antennas in terms of their realized gain~\cite[Fig.~1]{IEEE_standard_for_definitions_of_terms_for_antennas}, which relates the radiation intensity in a given direction to that of an ideal isotropic antenna that radiates the entire power available from the PA.
The \emph{radiation intensity}, i.e., the power radiated per unit solid angle into the direction~$(\theta,\varphi)$, is given by
\begin{align}
    I(\phs{v}_\up{Tx},\vect{x};\theta,\varphi)
    \triangleq
    \|\phv{a}_\up{F}(\theta,\varphi)\|_2^2,
    \label{eq:radiation_intensity}
\end{align}
and the \emph{PA available power} is given by
\begin{align}
    P_\up{A}
    \triangleq
    \frac{|\phs{v}_\up{Tx}|^2}{4\,\Re\{Z_\up{Tx}\}}.
    \label{eq:defi_PA}
\end{align}

In the single-feed scenario considered here, the \emph{realized gain} of the configuration~$\vect{x}$ in the direction~$(\theta,\varphi)$ does not depend on the PA voltage~$\phs{v}_\up{Tx}$ and is given by
\begin{align}
    G_\up{real}(\vect{x};\theta,\varphi)
    &\triangleq
    \frac{4\pi\,I(\phs{v}_\up{Tx},\vect{x};\theta,\varphi)}{P_\up{A}}
    \\
    &=
    16\pi\,\Re\{Z_\up{Tx}\}\,
    \|\mathbb{G}(\vect{x};\theta,\varphi)\|_2^2. 
    \label{eq:realized_gain}
\end{align}

\section{Simulating Pixel Antennas}\label{sec:simulating_pixel_antenna}

In this section, we detail how pixel antennas can be accurately simulated with full-wave EM software such as Ansys HFSS~\cite{ansys_hffs}.

\begin{figure}
    \centering
    \includegraphics{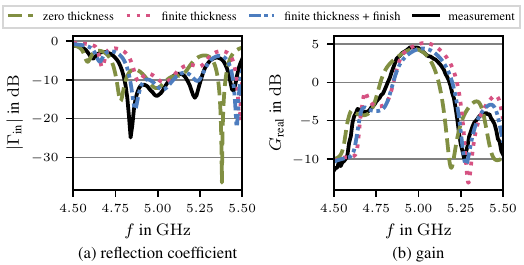}
\caption{Measured and simulated input reflection coefficient~$\Gamma_\up{in}$ in~\fref{eq:input_reflection} and (boresight) realized gain~$G_\up{real}$ in~\fref{eq:realized_gain} of the optimized $13\times 9$ pixel antenna from~\fref{sec:measurements}. The metallic components are simulated as either (i)~lossy zero-thickness copper sheets, (ii)~copper with finite thickness, or (iii)~copper with finite thickness and ENIG surface finish. From these results, we conclude that accurate predictions require both modeling the thickness of the copper layer and modeling the surface finish.}
\label{fig:conductor_models}
\end{figure}

\subsection{Components of Pixel Antennas}\label{sec:pixel_antenna_structure}

The pixel antennas considered in this work consist of the components illustrated in~\fref{fig:pixel_illustration}. 
The pixels are metallic patches that are arranged on the top side of the substrate; the bottom side of the substrate is covered by a metallic ground plane.
A connection is a metallic strip between two neighboring pixels, which is present if the potential connection is closed and absent if it is open.
The antenna is excited through a feed line that leads from a connector to one of the pixels.\footnote{Other feeding structures, e.g., coaxial probe feeds, might also be possible.}
The metal surfaces on the top side are usually covered by a surface finish, e.g., electroless nickel immersion gold (ENIG).

\subsection{Simulation in Ansys HFSS}\label{sec:implementation}

We now detail how we model each component of a pixel antenna in Ansys HFSS.

\subsubsection{Substrate and Non-Configurable Metallic Components}

We model the substrate as a three-dimensional object with the corresponding material properties.
For the non-configurable metallic components, there are three modeling options, in order of increasing accuracy and computational cost: (i)~zero-thickness sheets, (ii)~three-dimensional objects with the thickness of the metal layer, and (iii)~the same three-dimensional objects, additionally covered by the surface finish.
\fref{fig:conductor_models} compares the simulated input reflection coefficient~$\Gamma_\up{in}$ in~\fref{eq:input_reflection} and the simulated realized gain~$G_\up{real}$ in~\fref{eq:realized_gain} for these three options with measurements of a fabricated pixel antenna.
Note that all three simulations are full-wave EM simulations in which the closed connections are modeled as metal.\footnote{Our circuit-theory-based pixel antenna model is therefore not used in this experiment.}

As shown in~\fref{fig:conductor_models}, the third option agrees best with the measurements.
The reason is that, although most of the current flows on the lower side of the metal surfaces, a non-negligible part flows on the upper side.
Therefore, in a full-wave EM simulation, it is beneficial to model both the metal thickness and the surface finish, since the latter affects the current on the upper side.

\subsubsection{Potential Connections}

\begin{figure}
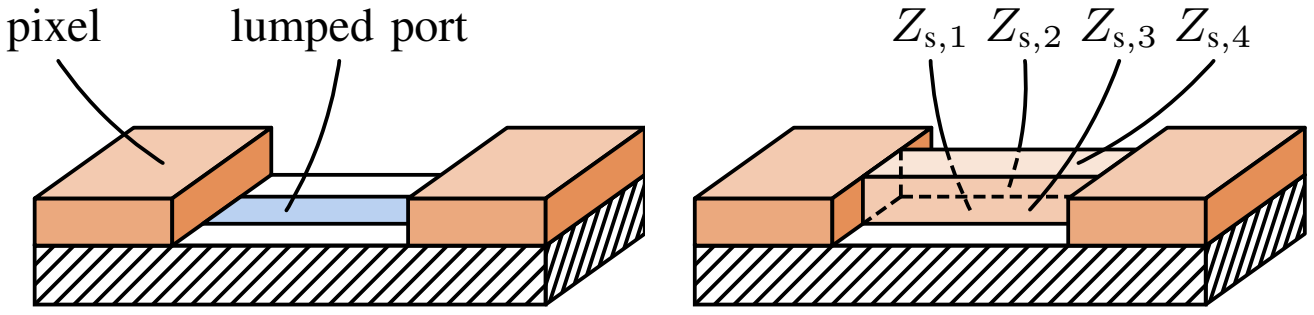

    \centering
    \subfloat[lumped port]{\begin{tikzpicture}

\tikzset{myfig/.pic={
  \input{tikzfigs/connection_model/common}
  \begin{scope}[cn3d, font=\small]

    \cnSubstrate
    \cnPixelLeft

    \filldraw[td/narrow, line join=round, fill=cnport!35]
        (0,\cnYa,0) -- (\cnL,\cnYa,0) -- (\cnL,\cnYb,0) -- (0,\cnYb,0) -- cycle;

    \cnPixelRight

    \node[anchor=base] at (-\cnP+1,0,\cnT+8) {pixel};
    \tdLabelLine{(-\cnP/2+0.5,\cnYm,\cnT)}{(-\cnP+1.2,0,\cnT+7)}{0.1}

    \node[anchor=base] at (\cnL/2+3,0,\cnT+8) {lumped port};
    \tdLabelLine{(4,\cnYa+0.6,0.5)}{(\cnL/2+2.5,0,\cnT+7)}{-0.1}
  \end{scope}
}}

\tdPrintFig[padding=1mm, width=0.49\columnwidth]{myfig}

\end{tikzpicture}\label{fig:connection_model_lumped}}
    \hfill
    \subfloat[surface impedance sheets]{\begin{tikzpicture}

\newcommand{\cnHiddenLabel}[3]{%
    \begin{pgfinterruptboundingbox}
    \begin{scope}[even odd rule]
        \clip (-60,0,-60) rectangle (60,0,60)
            (0,\cnYa,0) -- (\cnL,\cnYa,0) -- (\cnL,\cnYa,\cnT)
            -- (\cnL,\cnYb,\cnT) -- (0,\cnYb,\cnT) -- (0,\cnYa,\cnT) -- cycle;
        \tdLabelLine{#1}{#2}{#3}
    \end{scope}
    \begin{scope}
        \clip (0,\cnYa,0) -- (\cnL,\cnYa,0) -- (\cnL,\cnYa,\cnT)
            -- (\cnL,\cnYb,\cnT) -- (0,\cnYb,\cnT) -- (0,\cnYa,\cnT) -- cycle;
        \tdLabelLine[cnHidden]{#1}{#2}{#3}
    \end{scope}
    \end{pgfinterruptboundingbox}%
}

\tikzset{myfig/.pic={
  \input{tikzfigs/connection_model/common}
  \begin{scope}[cn3d, font=\small]

    \tikzset{cnSheet/.style={td/narrow, line join=round},
             cnHidden/.style={td/hidden, line width=\tdvalue{narrow width},
                              dash pattern=on 0.8mm off 0.4mm}}

    \cnSubstrate
    \cnPixelLeft

    \filldraw[cnSheet, fill=pxcopper!40] (0,\cnYa,0) -- (\cnL,\cnYa,0)
        -- (\cnL,\cnYa,\cnT) -- (0,\cnYa,\cnT) -- cycle;
    \filldraw[cnSheet, fill=pxcopper!20] (0,\cnYa,\cnT) -- (\cnL,\cnYa,\cnT)
        -- (\cnL,\cnYb,\cnT) -- (0,\cnYb,\cnT) -- cycle;

    \draw[cnHidden] (0,\cnYb,0) -- (0,\cnYa,0);
    \draw[cnHidden] (0,\cnYb,0) -- (0,\cnYb,\cnT);
    \draw[cnHidden] (0,\cnYb,0) -- (\cnL,\cnYb,0);

    \cnPixelRight

    \def\cnLab{\cnT+7}
    \foreach \lx/\i in {5/1, 9.8/2, 14.6/3, 19.4/4} {
        \node[anchor=base] at (\lx,0,\cnLab+1) {$Z_{\up{s},\i}$};
    }
    \cnHiddenLabel{(4.5,\cnYm,0)}{(5,0,\cnLab)}{0.1}              
    \cnHiddenLabel{(5.5,\cnYb,\cnT*0.2)}{(9.8,0,\cnLab)}{-0.1}    
    \tdLabelLine{(8.5,\cnYa,\cnT*0.3)}{(14.6,0,\cnLab)}{-0.1}     
    \tdLabelLine{(10,\cnYm,\cnT)}{(19.4,0,\cnLab)}{-0.1}          
  \end{scope}
}}

\tdPrintFig[padding=1mm, width=0.49\columnwidth]{myfig}

\end{tikzpicture}\label{fig:connection_model_sheets}}
\caption{Connection between two pixels in Ansys HFSS. (a)~For extracting the circuit-theory-based model parameters, a lumped port replaces the connection. (b)~In a typical full-wave EM simulation, a closed connection is modeled as four sheets, each with its own surface impedance.}
\label{fig:connection_model}
\end{figure}

In contrast to the non-configurable metallic components, the~$C$ potential connections are not modeled as metal.
Instead, each of them is replaced by a port.
For this purpose, we use \emph{lumped ports}, which Ansys HFSS represents as two-dimensional sheets.
The pixels themselves remain three-dimensional objects covered by the surface finish.
As illustrated in~\fref{fig:connection_model_lumped}, each sheet lies on the substrate and connects two neighboring pixels.
We place the sheets on the substrate because, if a potential connection is closed, most of the current flows on the lower side of the connection.\footnote{In our experiments, we observe that the vertical position of the lumped port has only a minor influence on the results.}

Next, one must choose the high-impedance value~$Z_\up{open}$ and the low-impedance value~$Z_\up{closed}$ so that the behavior of both an open and a closed potential connection is adequately modeled. 
A common choice in the existing literature is to model an open potential connection as an open circuit, i.e.,~\mbox{$Z_\up{open}=\infty$}, and a closed potential connection as a short circuit, i.e.,~\mbox{$Z_\up{closed}=\SI{0}{\ohm}$}~\cite{shen_wong_murch_antenna_coding_empowered_by_pixel_antennas,chen_cheng_yang_liao_peng_ding_an_efficient_near_field_equivalent_source_based_internal_multiport_method_for_analysis_and_optimization_of_pixel_antennas}. 
From our experiments, we conclude that, indeed, $Z_\up{open}=\infty$ is a good choice and that no parasitic effects need to be modeled here. 
The choice of~$Z_\up{closed}$ is more critical.
Choosing~\mbox{$Z_\up{closed}=\SI{0}{\ohm}$} leads to relatively large prediction errors. 
The reason is that Ansys HFSS represents a lumped port as an ideal two-dimensional sheet between the two pixels (see~\fref{fig:connection_model_lumped}), whereas a fabricated connection is a three-dimensional metallic strip with finite conductivity (see~\fref{fig:connection_model_sheets}).
To compensate for this difference, we choose
\begin{align}
    Z_\up{closed}
    &=
    Z_\up{strip}-Z_\up{port},
    \label{eq:z_closed}
\end{align}
where $Z_\up{strip}$ is the impedance of the three-dimensional metallic strip that forms the connection and $Z_\up{port}$ is the impedance of the two-dimensional sheet that forms the lumped port.
Because Ansys HFSS by default includes the effect of~$Z_\up{port}$ in the simulation results, we subtract it in~\fref{eq:z_closed} to avoid accounting for it twice.

\begin{figure}
    \centering
    \includegraphics{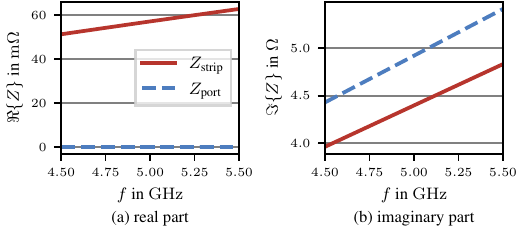}
\caption{Impedance~$Z_\up{strip}$ of the three-dimensional metallic strip that forms a connection and impedance~$Z_\up{port}$ of the two-dimensional sheet that forms a lumped port over frequency~$f$. Shown are (a)~the real part and (b)~the imaginary part. The difference between the two impedances is the impedance~$Z_\up{closed}$ of a closed potential connection (cf.~\fref{eq:z_closed}).}
\label{fig:connection_impedances}
\end{figure}

Before we can actually compute~$Z_\up{strip}$, we must analyze how Ansys HFSS models a metallic strip.
Because the current flows mainly within the skin depth below the surface of a conductor, Ansys HFSS models each face of the metallic strip as a sheet with a material-dependent surface impedance.
Metallic strips are therefore represented by four sheets forming their lateral surface (see~\fref{fig:connection_model_sheets}). 
Note that the bottom sheet faces the substrate and has the surface impedance of bare copper.
The other three sheets are covered by the surface finish and therefore have a different surface impedance.
We calculate these surface impedances in the same way as Ansys HFSS~\cite[Ch.~28]{ansys_hfss_help}.
In order to calculate the impedance~$Z_\up{strip}$ from the surface impedances of its four sheets, we use the method proposed in~\cite[Sec.~4]{hoer_love_exact_inductance_equations_for_rectangular_conductors_with_applications_to_more_complicated_geometries}, which discretizes the strip, solves for the current in each element, and obtains the impedance from these currents. 
Analogously, we use this method to calculate~$Z_\up{port}$ from the surface impedance of its single sheet. 
\fref{fig:connection_impedances} shows both resulting impedances over frequency.

\begin{figure}
    \centering
    \includegraphics{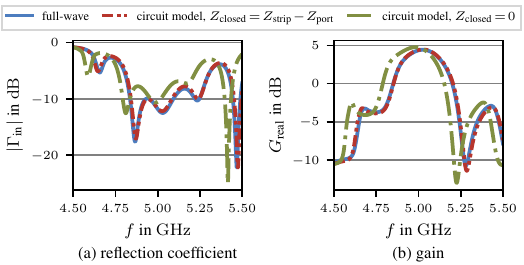}
\caption{Input reflection coefficient~$\Gamma_\up{in}$ in~\fref{eq:input_reflection} and (boresight) realized gain~$G_\up{real}$ in~\fref{eq:realized_gain} of the optimized~$13\times 9$ pixel antenna from~\fref{sec:measurements}. The shown values are obtained either (i)~directly from a full-wave EM simulation, (ii)~from our circuit model with~\mbox{$Z_\up{closed}=Z_\up{strip}-Z_\up{port}$}, or (iii)~from our circuit model with~$Z_\up{closed}=\SI{0}{\ohm}$. These results show that choosing~\mbox{$Z_\up{closed}=Z_\up{strip}-Z_\up{port}$} leads to much better agreement between the full-wave EM simulation and the circuit model than choosing~\mbox{$Z_\up{closed}=\SI{0}{\ohm}$}.}
\label{fig:hfss_vs_circuit_model_example}
\end{figure}

\fref{fig:hfss_vs_circuit_model_example} shows the input reflection coefficient~$\Gamma_\up{in}$ in~\fref{eq:input_reflection} and the realized gain~$G_\up{real}$ in~\fref{eq:realized_gain} for a pixel antenna. 
These quantities are obtained (i)~directly from a full-wave EM simulation (which we use as a reference for this experiment), (ii)~from our circuit model with~\mbox{$Z_\up{closed}=Z_\up{strip}-Z_\up{port}$}, and (iii)~from our circuit model with~$Z_\up{closed}=\SI{0}{\ohm}$.
Clearly, choosing~\mbox{$Z_\up{closed}=Z_\up{strip}-Z_\up{port}$} leads to much better agreement between the full-wave EM simulation and the circuit model than choosing~\mbox{$Z_\up{closed}=\SI{0}{\ohm}$}.

\subsection{Computer-Assisted Pixel Antenna Configuration}\label{sec:optimization}

As mentioned earlier, designing a pixel antenna is equivalent to choosing a configuration vector~$\vect{x}$. 
We now discuss a method to choose~$\vect{x}$ such that it maximizes a given objective function.  
For the remainder of this work, we define the objective function as the logarithm of the realized gain\footnote{Here, we make the dependence of the realized gain on the frequency~$f$ explicit.} in the boresight direction~$(\theta_\up{b},\varphi_\up{b})$, integrated over an \emph{optimized frequency range}~$\set{F}_\up{opt}\subset\mathbb{R}$.
Specifically, the objective function is defined as
\begin{align}
    J(\vect{x})
    \triangleq
    \int_{\set{F}_\up{opt}}
    \log G_\up{real}(\vect{x};f,\theta_\up{b},\varphi_\up{b})\,\up{d}f. 
    \label{eq:objective}
\end{align}
This objective function~$J(\vect{x})$ can be interpreted as proportionally fair~\cite{kelly_charging_and_rate_control_for_elastic_traffic} across the frequency range~$\set{F}_\up{opt}$.

\begin{figure}
    \centering
    \includegraphics[width=0.7\columnwidth]{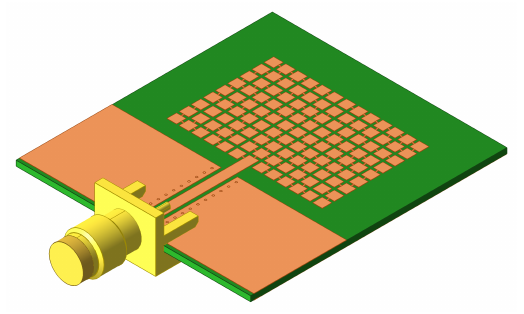}
\caption{Ansys HFSS screenshot of the optimized $13\times 9$ pixel antenna from~\fref{sec:measurements}, including the feed line and the SMA connector used to connect the antenna to the vector network analyzer.}
\label{fig:hfss_pixel_antenna}
\end{figure}

Our goal is to solve the following optimization problem:
\begin{align}
    \vect{x}^\star
    \in
    \argmax_{\vect{x}\in\{0,1\}^C}
    \;
    J(\vect{x}).
    \label{eq:optimization_problem}
\end{align}
This problem is of combinatorial nature, and the use of an exhaustive search is computationally prohibitive due to the astronomically large number~$2^C$ of possible configurations.
Nonetheless, many heuristic algorithms exist to find approximate solutions to such discrete optimization problems~\cite{gendreau_potvin_handbook_of_metaheuristics}.
In this work, we use simulated annealing~\cite[Ch.~1]{gendreau_potvin_handbook_of_metaheuristics}, which is simple to implement and performs well in our experiments, but is \emph{not} guaranteed to find an optimal configuration vector~$\vect{x}^\star$. 


\section{Results}\label{sec:results}
We now first evaluate the accuracy of the circuit-theory-based model detailed in~\fref{sec:circuit_model} by comparing its predictions with full-wave EM simulations.  
Second, we confirm that these full-wave EM simulations are a valid reference by comparing them with real-world measurements. 

\subsection{Considered Pixel Antennas}\label{sec:fabricated_pixel_antennas}

Using the computer-assisted design process detailed in~\fref{sec:optimization}, we design pixel antennas with various numbers of pixels. 
Specifically, we design pixel antennas---which all have a ``height'' of 9 pixels---with ``widths'' of 1, 3, 5, 7, 9, 11, 13, 15, 17, 25, 33, 41, 49, and 57 pixels. 
For each size, we run the simulated annealing algorithm 50 times with different random initializations, which yields 50~optimized pixel antennas per size. 
All pixel antennas are optimized for the frequency range~$\set{F}_\up{opt}$ from~\SI{4.88}{\giga\hertz} to~\SI{5.12}{\giga\hertz}.
All considered pixel antennas use a Rogers RO4003C substrate with standard 1\,oz copper (\SI{35}{\micro\meter} thick) and an ENIG surface finish.
They are fed through a grounded coplanar waveguide with a characteristic impedance of~\SI{50}{\ohm}, which leads from an edge-mounted SMA connector~\cite{amphenol_rf_sma_pcb_end_launch_straight_jack} to one of the pixels.
\fref{fig:hfss_pixel_antenna} shows an Ansys HFSS screenshot of the optimized $13\times 9$ pixel antenna from~\fref{sec:measurements} as an example.

\begin{figure}
    \centering
    \includegraphics{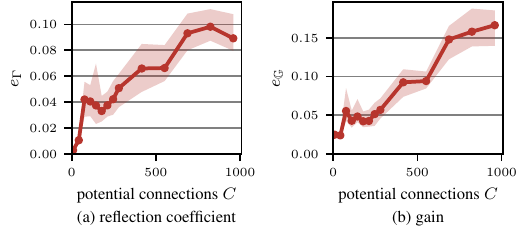}
\caption{(a)~Reflection error~$e_{\Gamma}$ in~\fref{eq:reflection_error} and (b)~relative far-field error~$e_{\mathbb{G}}$ in~\fref{eq:far_field_error} of our circuit-theory-based pixel antenna model from~\fref{sec:circuit_model} over the number of potential connections~$C$. Full-wave EM simulations serve as the reference. The lines show the median over 50~optimized pixel antennas, and the shaded areas extend from the 25th to the 75th percentile. Although both errors grow with~$C$, they remain small even for large pixel antennas with hundreds of potential connections. This shows that both errors scale favorably with~$C$.}
\label{fig:circuit_model_error_over_connections}
\end{figure}

\subsection{Error Metrics}\label{sec:error_metrics}

To quantify the discrepancy between the predictions of our circuit model and those of a full-wave EM simulation, we use two error metrics that are both based on the root-mean-square (RMS) norm over an \emph{evaluated frequency range}~$\set{F}_\up{eval}
\subset\mathbb{R}$. 
To this end, we define the RMS norm of a function~$g$ as\footnote{With a slight abuse of notation, $\|g(f)\|$ denotes the absolute value if $g(f)$ is a scalar and the norm over all directions if $g(f)$ is a gain operator; this norm is defined as $\|\mathbb{G}\|^2\triangleq\int_0^{2\pi}\!\int_0^{\pi}\|\mathbb{G}(\theta,\varphi)\|_2^2\sin\theta\,\up{d}\theta\,\up{d}\varphi$.}
\begin{align}
    \|g\|_\up{RMS}^2
    \triangleq
    \frac{1}{|\set{F}_\up{eval}|}
    \int_{\set{F}_\up{eval}}
    \|g(f)\|^2\,\up{d}f,
    \label{eq:rms_norm}
\end{align}
where $|\set{F}_\up{eval}|$ is the width of the evaluated frequency range.
In what follows, we use $\set{F}_\up{eval}=[4.5,5.5]\,\si{\giga\hertz}$. 
The first error metric is the \emph{reflection error}
\begin{align}
    e_{\Gamma}(\vect{x})
    \triangleq
    \big\|\Gamma_\up{in}^{\up{circ}}(\vect{x})-\Gamma_\up{in}^{\up{fw}}(\vect{x})\big\|_\up{RMS},
    \label{eq:reflection_error}
\end{align}
where $\Gamma_\up{in}^{\up{circ}}(\vect{x})$ and~$\Gamma_\up{in}^{\up{fw}}(\vect{x})$ denote the input reflection coefficients in~\fref{eq:input_reflection} obtained from our circuit model and from a full-wave EM simulation, respectively.
The second error metric is the \emph{relative far-field error}
\begin{align}
    e_{\mathbb{G}}(\vect{x})
    \triangleq
    \frac{\big\|\mathbb{G}^{\up{circ}}(\vect{x})-\mathbb{G}^{\up{fw}}(\vect{x})\big\|_\up{RMS}}{\big\|\mathbb{G}^{\up{fw}}(\vect{x})\big\|_\up{RMS}},
    \label{eq:far_field_error}
\end{align}
where $\mathbb{G}^{\up{circ}}(\vect{x})$ and~$\mathbb{G}^{\up{fw}}(\vect{x})$ denote the gain operators in~\fref{eq:gain_operator} obtained from our circuit model and from a full-wave EM simulation, respectively. 
Note that~$e_{\mathbb{G}}(\vect{x})$ captures discrepancies not only in gain but also in phase and polarization. 

\subsection{Accuracy of Our Circuit-Theory-Based Model}\label{sec:circuit_model_accuracy}

\fref{fig:circuit_model_error_over_connections} shows the reflection error~$e_{\Gamma}$ and the relative far-field error~$e_{\mathbb{G}}$ over the number of potential connections~$C$.
The lines show the median over 50~optimized pixel antennas,\footnote{Simulated annealing yields different optimized configuration vectors for different random initializations.} and the shaded areas extend from the 25th to the 75th percentile.

\begin{figure}
    \centering
    \includegraphics{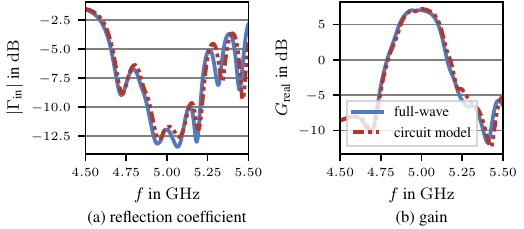}
\caption{Input reflection coefficient~$\Gamma_\up{in}$ in~\fref{eq:input_reflection} and (boresight) realized gain~$G_\up{real}$ in~\fref{eq:realized_gain} of an optimized~$57\times 9$ pixel antenna with 960~potential connections, whose error is at the 75th percentile in~\fref{fig:circuit_model_error_over_connections}. The shown values are obtained either (i)~directly from a full-wave EM simulation or (ii)~from our circuit-theory-based model. These results show that our circuit model agrees well with the full-wave EM simulation even for a pixel antenna with almost 1000~potential connections.}
\label{fig:hfss_vs_circuit_model_p75_57x9}
\end{figure}

\begin{figure}
    \centering
    \includegraphics[width=0.99\columnwidth]{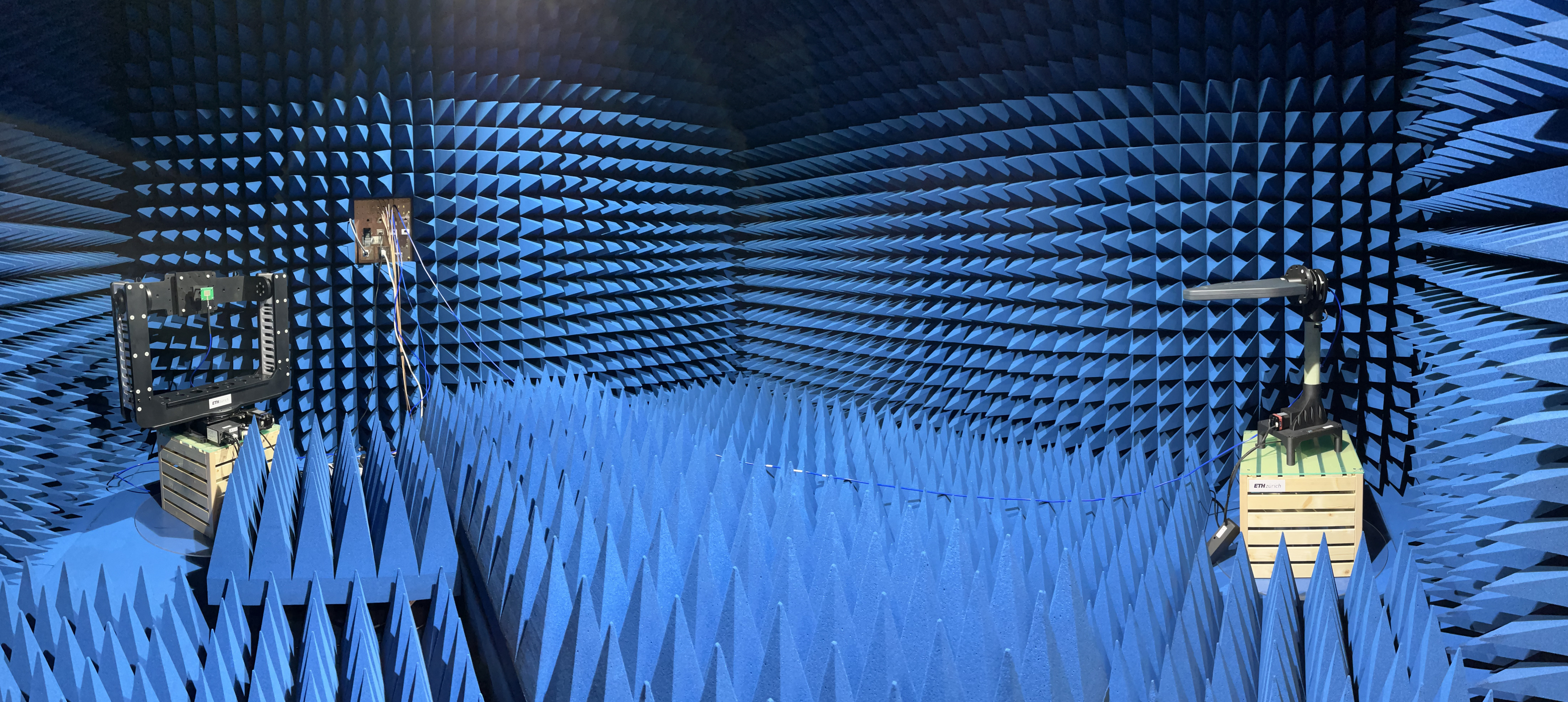}
\caption{Measurement setup in our anechoic chamber at ETH Zurich with the pixel antenna under test (left) and the measurement antenna (right).}

\label{fig:anechoic_chamber}
\end{figure}
\begin{figure*}
    \centering
    \hspace*{0.056\textwidth}%
    \begin{minipage}{0.925\textwidth}%
        \subfloat[$1\times9$]{\includegraphics[height=0.083\linewidth]{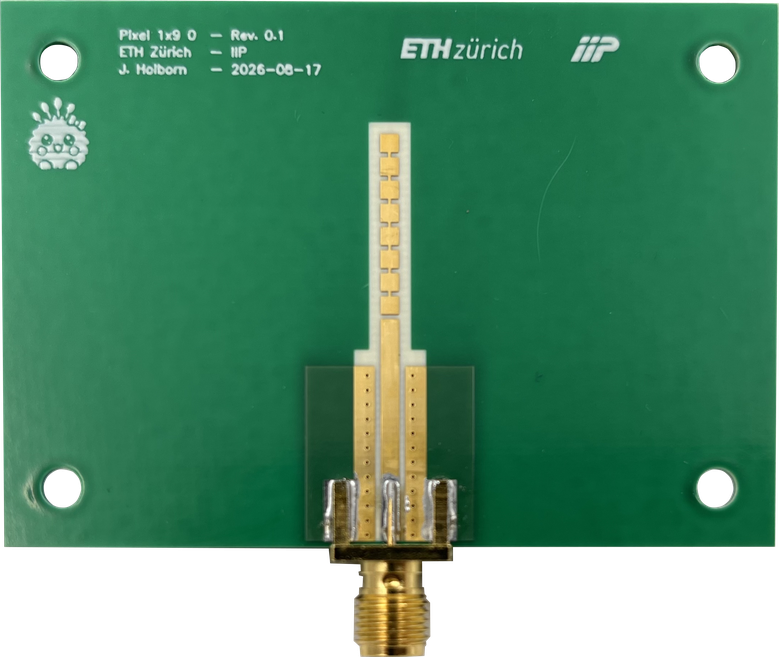}}\hfill
        \subfloat[$3\times9$]{\includegraphics[height=0.083\linewidth]{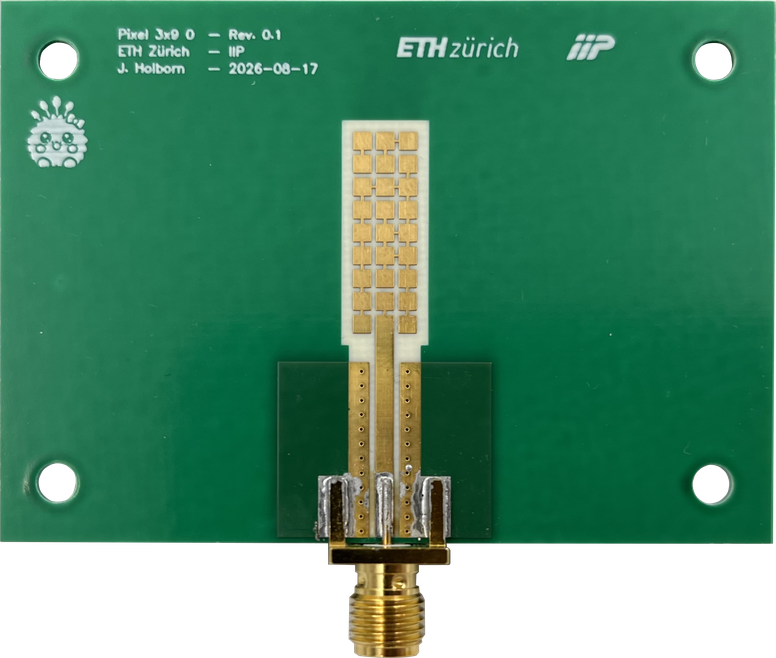}}\hfill
        \subfloat[$5\times9$]{\includegraphics[height=0.083\linewidth]{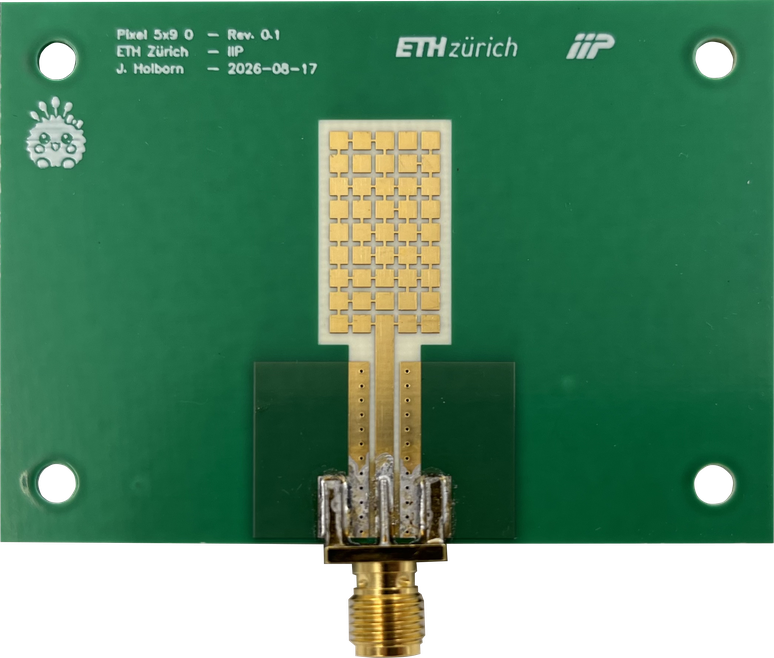}}\hfill
        \subfloat[$7\times9$]{\includegraphics[height=0.083\linewidth]{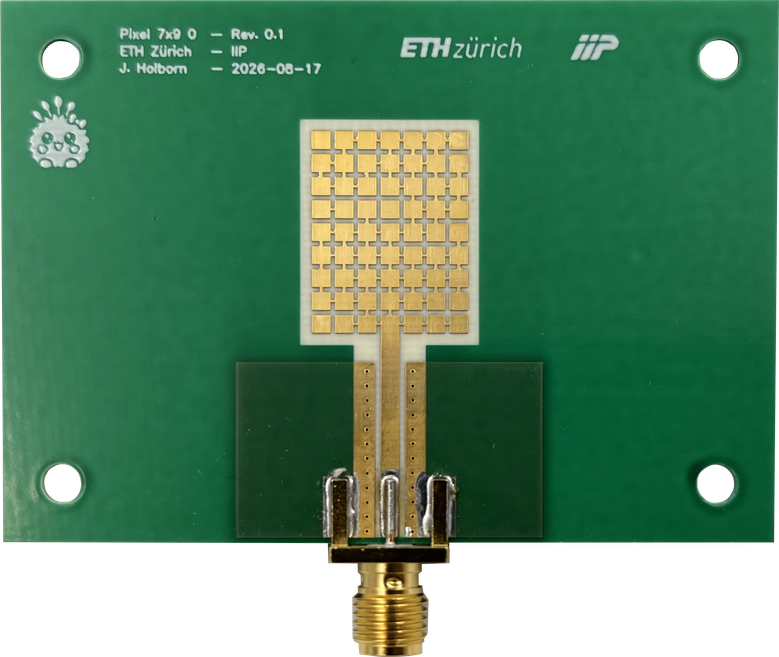}}\hfill
        \subfloat[$9\times9$]{\includegraphics[height=0.083\linewidth]{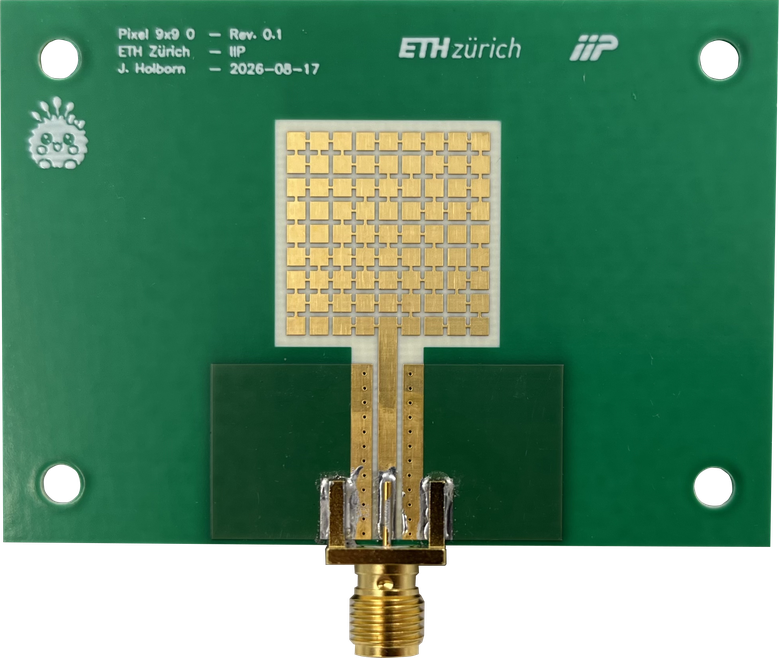}}\hfill
        \subfloat[$11\times9$]{\includegraphics[height=0.083\linewidth]{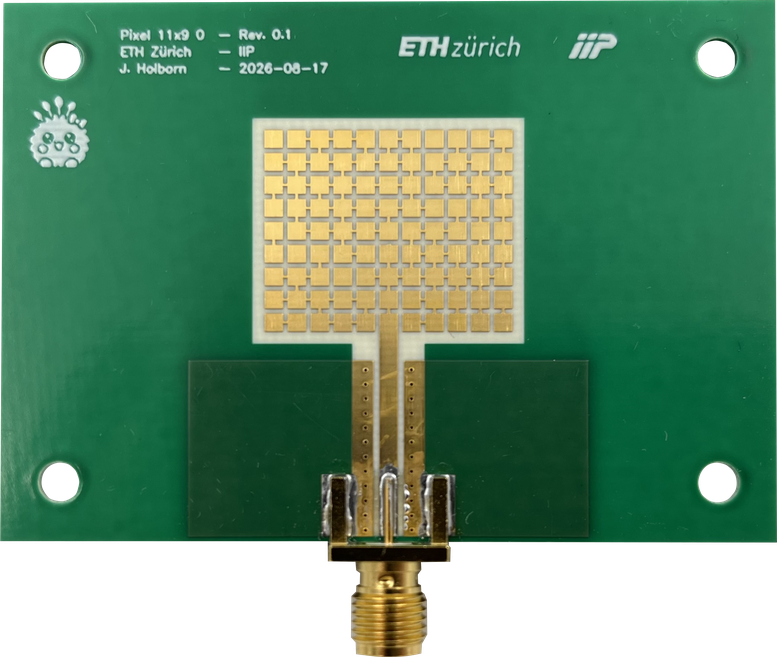}}\hfill
        \subfloat[$13\times9$]{\includegraphics[height=0.083\linewidth]{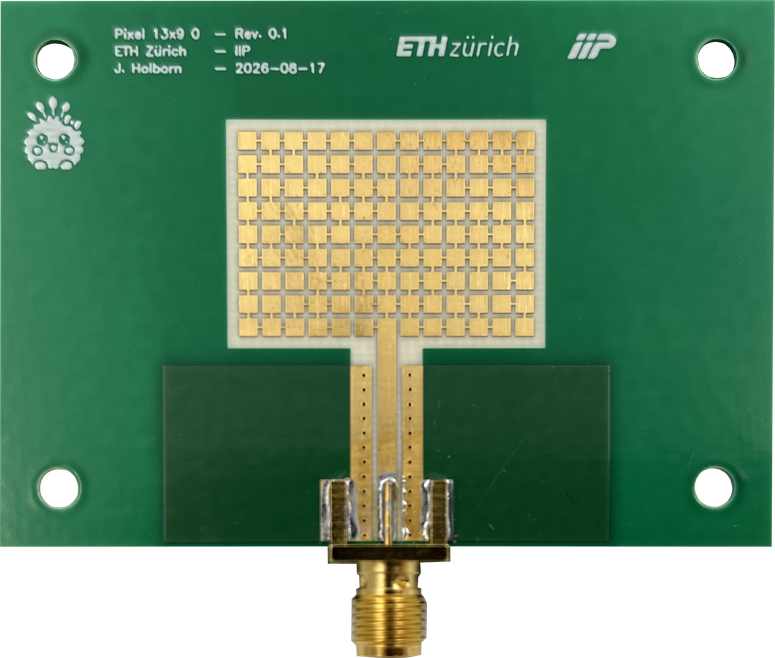}}\hfill
        \subfloat[$15\times9$]{\includegraphics[height=0.083\linewidth]{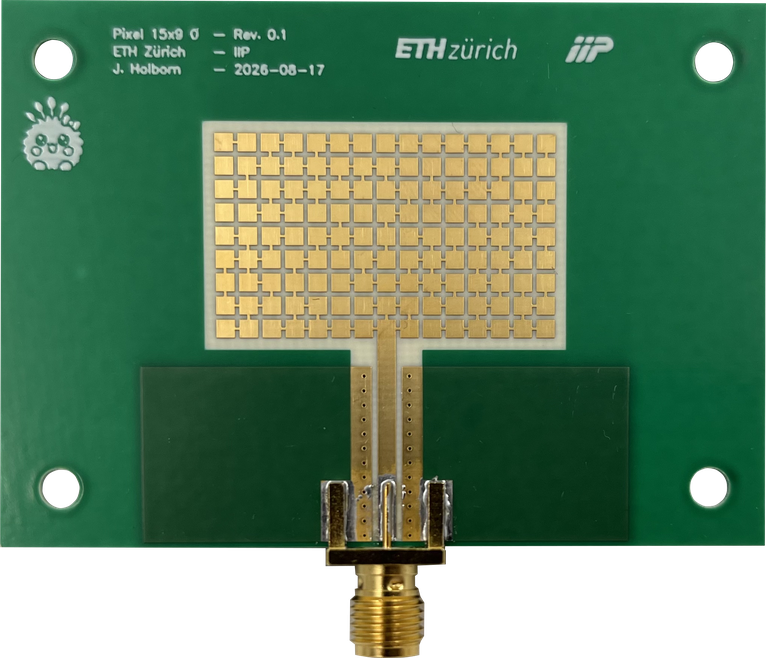}}\hfill
        \subfloat[$17\times9$]{\includegraphics[height=0.083\linewidth]{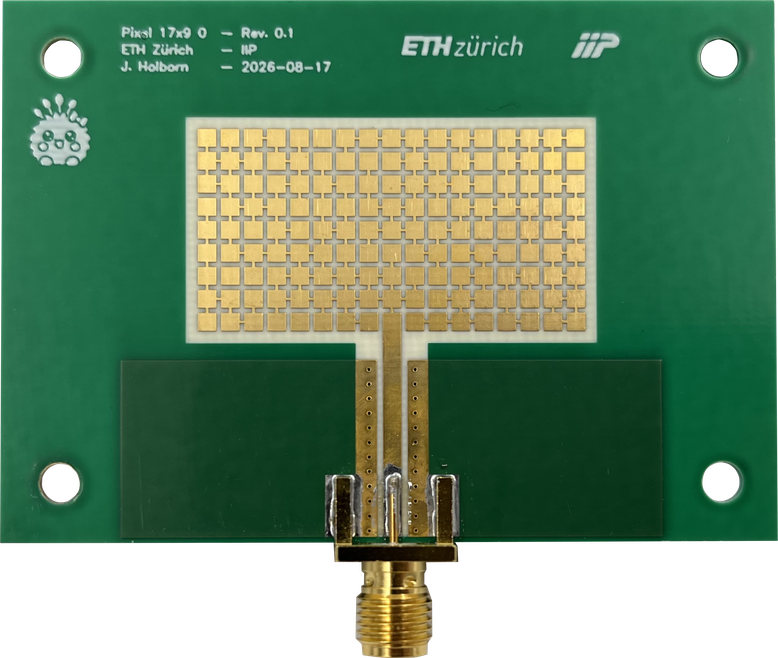}}
    \end{minipage}\hspace*{0.00\textwidth}%
\caption{The nine fabricated pixel antennas. The subfigure captions give the dimensions of the antennas in pixels.}
\label{fig:pixel_antennas_real}
\end{figure*}
\begin{figure*}
    \centering
    \includegraphics{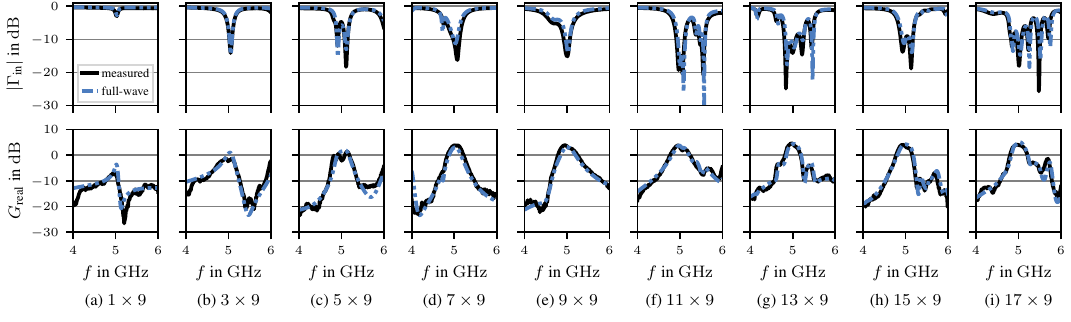}
\caption{Measured and simulated input reflection coefficient~$\Gamma_\up{in}$ in~\fref{eq:input_reflection} and (boresight) realized gain~$G_\up{real}$ in~\fref{eq:realized_gain} of the nine fabricated pixel antennas. The full-wave EM simulations agree well with the measurements. This validates the full-wave EM simulation results as a reference in~\fref{sec:circuit_model_accuracy} to evaluate the accuracy of our circuit-theory-based model.}
\label{fig:measurements_vs_hfss}
\end{figure*}

Both errors grow slowly with~$C$.
For the largest considered pixel antenna size, which has 960~potential connections, \fref{fig:hfss_vs_circuit_model_p75_57x9} compares the predictions of our circuit model with a full-wave EM simulation for the configuration at the 75th percentile of the error.
Even for this configuration, the predicted input reflection coefficient and the predicted realized gain closely follow the full-wave EM simulation.
In summary, both errors grow with~$C$ but remain small even for pixel antennas with almost 1000~potential connections, which shows that the error of the circuit model scales favorably with~$C$.

\subsection{Validity of Full-Wave EM Simulations for Pixel Antennas}\label{sec:measurements}

In order to demonstrate the validity of the full-wave EM simulation results used as a reference in~\fref{sec:circuit_model_accuracy}, we conduct a measurement campaign. 
To this end, we fabricate the nine optimized pixel antennas depicted in~\fref{fig:pixel_antennas_real}.

\subsubsection{Measurement Setup}

As part of this work, we measure the input reflection coefficient~$\Gamma_\up{in}$ in~\fref{eq:input_reflection} and the realized gain~$G_\up{real}$ in~\fref{eq:realized_gain} for the fabricated pixel antennas. 
The measurement setup is depicted in~\fref{fig:anechoic_chamber} and detailed in~\cite{holborn_a_reproducible_workflow_for_antenna_generation_and_measurement}. 

\subsubsection{Measurement Results}

\fref{fig:measurements_vs_hfss} compares the measured input reflection coefficient~$\Gamma_\up{in}$ and the measured realized gain~$G_\up{real}$ in the boresight direction with the corresponding full-wave EM simulations for the nine fabricated pixel antennas.
The measurements agree well with the full-wave EM simulations for all fabricated pixel antennas.
This agreement confirms that the full-wave EM simulations detailed in~\fref{sec:implementation} are a valid reference for evaluating the accuracy of our circuit model in~\fref{sec:circuit_model_accuracy}.
We attribute the remaining deviations to fabrication tolerances and to the non-ideal measurement environment, e.g., residual reflections in the anechoic chamber.

\section{Conclusions}\label{sec:conclusions}

In this work, we have demonstrated---with numerical simulations and real-world measurements---that the accuracy of circuit-theory-based models can scale favorably with the number of potential connections of a pixel antenna. 
Specifically, we conclude that large pixel antennas with hundreds of potential connections can be represented by a circuit model that is not only \emph{efficient} (computationally fast) but also \emph{physically consistent} (in agreement with Maxwell's equations).

We have thereby demonstrated that circuit-theory-based modeling is a promising approach for advancing computer-assisted and model-based antenna design---even for complex and large antenna structures.

\balance
\bstctlcite{IEEEexample:BSTcontrol}
\bibliographystyle{IEEEtran}
\bibliography{bib/publishers,bib/journals_proceedings_ect,bib/library}
\balance

\end{document}